\documentclass[aps,prb,reprint,amsmath,amssymb,superscriptaddress,floatfix]{revtex4-2}
\usepackage{graphicx,bm,dcolumn}
\usepackage{xcolor}
\definecolor{ink}{RGB}{10,79,115}
\usepackage[colorlinks=true,citecolor=ink,linkcolor=ink,urlcolor=ink]{hyperref}
\newcommand{\q}{\bm q}
\newcommand{\kvec}{\bm k}
\newcommand{\Q}{\bm Q}
\newcommand{\R}{\bm R}
\newcommand{\eff}{\mathrm{Cr}}
\newcommand{\mub}{\mu_{\mathrm B}}
\newcommand{\tr}{\operatorname{Tr}}
\newcommand{\diag}{\operatorname{diag}}
\newcommand{\im}{\operatorname{Im}}

\newcommand{\sw}{\mathrm{sw}}
\newcommand{\refdoi}[2]{\href{https://doi.org/#1}{#2}}
\begin{document}
\title{Exchange interactions in altermagnetic CrSb. I. Chiral magnon splitting}

\author{Zhen Zhang}
\email{zhenzhang@xmu.edu.cn}
\affiliation{Department of Physics, College of Physical Science and Technology, Xiamen University, Xiamen 361005, China}

\author{Vladimir Antropov}
\email{antropov@ameslab.gov}
\affiliation{Department of Physics and Astronomy, Iowa State University, Ames, Iowa 50011, USA}
\affiliation{Ames National Laboratory, Ames, Iowa 50011, USA}

\begin{abstract}
CrSb exhibits a large electronic spin splitting despite its vanishing net magnetization. Magnons of opposite circular polarization can also have different energies at the same wave vector. Using the frequency-dependent inverse transverse susceptibility, we find that the splitting originates mainly from unequal exchange interactions along Cr--Cr paths of equal length. Although Sb has no equilibrium moment, its induced polarization enhances this exchange difference and weakens the nearest interplane antiferromagnetic coupling. Electronic dynamics increase the energy splitting relative to static spin-wave theory. At fixed energy, the calculated momentum separation remains smaller than observed in neutron scattering. The predicted sign reversal of the magnetic circular dichroism is absent from the measured x-ray spectra.
\end{abstract}
\maketitle
\righthyphenmin=3 \lefthyphenmin=2 \emergencystretch=1em

\section{Introduction}
The Cr moments in CrSb compensate exactly, yet the electronic bands exhibit a large spin splitting~\cite{Yang,Singh}. The altermagnetic order persists well above room temperature~\cite{Yang}. Magnons in this metal can decay into electron--hole pairs, but inelastic neutron scattering (INS) shows that they remain coherent over a broad energy range~\cite{Singh}. The two circularly polarized modes disperse steeply, with an energy separation that depends on the direction of propagation and vanishes along symmetry directions~\cite{Singh,Zhang}.

In the hexagonal NiAs structure of CrSb, the Cr moments are parallel within each basal plane and antiparallel in adjacent planes. A screw operation maps one Cr sublattice onto the other and rotates the surrounding Sb octahedron. Diffraction measurements reveal an alternating anisotropy of the valence charge density on the two Cr sublattices and an anisotropic spin density~\cite{Misawa}. The magnetic symmetry allows bands of opposite spin to split away from the symmetry planes even without spin--orbit coupling (SOC)~\cite{Yang}.

At a distance of 8.99~\AA\ each Cr atom has twelve neighbors on its own magnetic sublattice. The positions of the intervening Sb atoms distinguish two sets of six exchange paths. The screw operation interchanges the sets on the two sublattices. Unequal exchange along these paths splits the circular modes along $\Gamma$--L but leaves them degenerate along the hexagonal axis~\cite{Zhang}.

Zhang \textit{et al.}~\cite{Zhang} identified these long-range paths as the main source of the splitting in linear spin-wave theory (LSWT). They obtained a maximum splitting of 9~meV in LSWT and about 30~meV in linear-response time-dependent density functional theory (LR-TDDFT). The latter calculation also predicted strong decay into electron--hole pairs. Using many-body perturbation theory (MBPT), Beida \textit{et al.}~\cite{Beida} found a splitting of 52~meV near $(0.28,0,0.28)$ and a strong momentum dependence of the damping. Tas~\cite{Tas} predicted different lifetimes for the two circular modes. The contribution of the static exchange to the high-energy splitting remains uncertain.

Early INS measurements established the steep spin-wave dispersion and the gap at the magnetic zone center~\cite{Cable}. Singh \textit{et al.}~\cite{Singh} subsequently observed coherent magnons up to about 230~meV. At 180~meV they resolved two peaks along $(H,0,2.85)$ and a single peak along $(K,-2K,2.85)$. The measured separation of the two peaks was $0.17\pm0.01$ reciprocal lattice units (r.l.u.). The energy splitting of $27\pm2$~meV along $\Gamma$--L was inferred from a spin Hamiltonian. For short-range exchange, analytical spin-wave solutions relate energies at selected wave vectors directly to the exchange constants~\cite{Rezende}.

At fixed wave vector the splitting in LSWT depends on the difference between the two sublattice rotation energies. At fixed energy the momentum separation also depends on the slope of the common dispersion. The perpendicular scan measures this dispersion where the branches coincide. Magnetic circular dichroism in resonant inelastic x-ray scattering (RIXS) probes the relative spectral weights of the two modes~\cite{Biniskos,Elmers}.

By symmetry the integrated moment on Sb vanishes in the ordered crystal. A relative tilt of the Cr moments breaks the cancellation of the fields from neighboring Cr planes. To isolate the contribution of the induced Sb polarization to each exchange constant, we compare the same Cr rotation with the Sb moment held at zero and with it free to relax.

We determine the exchange from the fields needed to tilt the Cr moments. The inverse transverse susceptibility relates these fields to the transverse moments~\cite{Antropov,Solovyev,InvMS}. Woodgate \textit{et al.}~\cite{Woodgate} fitted four exchange constants to the interaction between fluctuations of the local moment orientations in paramagnetic CrSb. To our knowledge, this is the first determination of individual $J_{ij}$ in ordered bulk CrSb from the inverse transverse susceptibility with Sb free to polarize.

We calculate static exchange and the dynamical susceptibility from the same bands to determine how much the frequency dependence of the response changes the splitting. We compare the predicted sign of the dichroism across the two magnon peaks with RIXS spectra from two magnetic domains~\cite{BinData}.

The magnon splitting constrains the difference between the two exchanges at 8.99~\AA. In the companion paper~\cite{Thermal} (Paper~II) we examine how their mean affects the ordering temperature and how spin disorder modifies the exchange.

\section{Exchange from transverse rotations}
\subsection{Response of the ordered state}
The transverse response includes the two Cr and two Sb atoms in the unit cell. For each circular polarization, the external field $\bm b$ induces transverse moments $\delta\bm m$ according to
\begin{equation}
 \delta\bm m=\chi(\q,z)\bm b,\qquad
 \bm b=X(\q,z)\delta\bm m,\qquad X\equiv\chi^{-1}.
 \label{response_def}
\end{equation}
Here $z=E+i\eta$, $E=\hbar\omega$, and $\eta>0$ for the retarded response. The static exchange follows from the response at $z=0$. We express the site moments in $\mub$ and the fields that act on them in energy units. Then $\chi$ has units of inverse energy and $X$ has units of energy. We calculate $X$ for all four sites before imposing any constraint on Sb.

In a common orthonormal basis, $P_i$ selects the orbitals on site $i$. We write the collinear Hamiltonian as $H^\sigma=\bar H-\sigma B$ with $\sigma=\pm1$ and $2B=H^\downarrow-H^\uparrow$. The equilibrium moments are $M_i=\tr(P_i m)$, where $m=\rho^\uparrow-\rho^\downarrow$. The operator for a small rotation of the nonlocal exchange field on site $i$ is $\beta_i=\{P_i,B\}/2$~\cite{Rot,Dy}. Each of the four transverse exchange fields can vary in strength while retaining its spatial form.

The independent-electron response to an applied field and to a rotation of the exchange field is
\begin{equation}
 {\cal P}(\q,z)=
 \begin{pmatrix}\chi_0&C\\ D_\beta&K\end{pmatrix},
 \label{bubble}
\end{equation}
where the first row and column describe coupling to the applied field through $P_i$ and the second describe rotations of the exchange field through $\beta_i$. With $c_i=\tr(\beta_i m)$ and $A=\chi_0^{-1}$, the inverse response including the induced field is~\cite{InvMS,Dy}
\begin{align}
 T&=\diag(c_i)-K+D_\beta A C, \nonumber\\
 X&=A-AC T^{-1}D_\beta A .
 \label{inverse}
\end{align}
Appendix~\ref{app_response} derives $\chi$ and $X$ from the same electronic transitions. A uniform rotation requires no applied field. The static susceptibility diverges for this mode, while $X$ in Eq.~(\ref{inverse}) stays finite and has a zero eigenvalue.

\subsection{Relaxation of Sb}
The subscripts $C$ and $L$ refer to the two Cr sites ($A$ and $B$) and the two Sb sites, respectively. For fixed transverse Cr moments, setting the external field on Sb to zero gives
\begin{align}
 \delta m_L&=-X_{LL}^{-1}X_{LC}\delta m_C,\nonumber\\
 X_{\eff}&=X_{CC}-X_{CL}X_{LL}^{-1}X_{LC}.
 \label{schur}
\end{align}
Where the inverses exist, the Cr susceptibility is $(X^{-1})_{CC}$ with Sb free to polarize and $(X_{CC})^{-1}$ with a compensating field that holds $\delta m_L=0$. A Cr tilt can polarize Sb even at $M_L=0$, so the two responses can differ.

For rotations about the same axis, $\delta m_i=M_i\theta_i$. With $M_C=\diag(M_A,M_B)$, a mode of wave vector $\q$ costs an exchange energy $\tfrac12\bm\theta^\dagger{\cal H}(\q)\bm\theta$ to second order in the angles, where
\begin{equation}
 {\cal H}(\q)=M_C X_{\eff}(\q,0)M_C .
 \label{H}
\end{equation}
We define the pair energies by
\begin{equation}
 {\cal E}=-\sum_{\langle ij\rangle} J_{ij}\,\bm e_i\cdot\bm e_j,
 \qquad J_{ij}=-s_i s_j {\cal H}_{ij}\quad(i\ne j),
 \label{J}
\end{equation}
where $\bm e_i$ is a unit vector, $s_i=\mathrm{sgn}(M_i)$, and each pair is counted once. We obtain $\mathcal H_{ij}$ by Fourier transforming Eq.~(\ref{H}) to real space. Positive $J$ favors ferromagnetic (FM) alignment and negative $J$ favors antiferromagnetic (AFM) alignment. The exchange constants in Eq.~(\ref{J}) apply to small rotations about the ordered state and may change at larger angles.

\subsection{Electronic structure and integration}
We used Quantum ESPRESSO 6.7~\cite{QE} with the Perdew--Burke--Ernzerhof functional~\cite{PBE} and the scalar-relativistic projector augmented-wave method~\cite{DalCorso}. We treated 14 electrons per Cr and 5 per Sb as valence electrons. The lattice constants were $a=4.124$~\AA\ and $c=5.459$~\AA~\cite{Biniskos}. The Cr sites are at $(0,0,0)$ and $(0,0,1/2)$ and the Sb sites at $(1/3,2/3,1/4)$ and $(2/3,1/3,3/4)$. We omitted SOC and the Hubbard correction. The plane-wave and density cutoffs were 50 and 480~Ry. The self-consistent calculation used a $12\times12\times8$ mesh and a Fermi--Dirac width of 0.004~Ry.

For each spin we projected 38 bands onto 28 orbitals derived from Cr $3s,3p,3d,4s$ and Sb $5s,5p$ states. We used energy-weighted atomic projections and polar orthogonalization to complete the basis, which contains 38 electrons per cell. Before symmetry averaging, the projected bands reproduce the electronic states up to 1.5~eV above the Fermi energy. We interpolated the bands by Fourier transformation from an $18\times18\times12$ mesh of $\kvec$ points. For states within 0.2~eV of the Fermi energy, the root-mean-square (rms) interpolation error at $\kvec$ points off the mesh is 0.43~meV.

At zero electronic temperature we held the self-consistent density fixed and integrated the projected propagators along an ellipse to obtain the static response [Eq.~(\ref{app_contour})]. For the corresponding retarded response, $\eta$ broadens the spin-flip spectrum without changing the zero-temperature occupations.

We calculated $J_{ij}$ on a $36\times36\times24$ electronic mesh and an $18\times18\times12$ mesh of wave vectors $\q$. For the INS scans we refined the electronic mesh up to $80\times80\times40$ at the same chemical potential. In each case we averaged the response matrices over electronic wave vectors before inversion. Appendix~\ref{numerics} gives the mesh dependence of the exchange and magnon splitting.

\section{Exchange in the ordered state}
\subsection{Induced moment on Sb}
The projected Cr moments are $\pm3.048\,\mub$, compared with $\pm2.724\,\mub$ inside the atomic spheres. The projection includes spin density outside the spheres.

When the Cr moments tilt relative to one another, their exchange fields no longer cancel at Sb. The induced transverse Sb moment is generally proportional to the tilt angle, so the energy changes as the square of the angle.

At every wave vector sampled, both eigenvalues of $X_{LL}(\q,0)$ are positive (1.656 to 2.087~eV). Allowing Sb to polarize therefore reduces the energy needed to tilt the Cr moments. If the tilt induces no moment on Sb, the second term in Eq.~(\ref{schur}) vanishes. The nearest interplane AFM exchange weakens by 19.16~meV, while the FM in-plane coupling strengthens by 10.90~meV (Table~\ref{tab:J}).

With the Sb moments held at zero, the inverse susceptibility and the constrained rigid-spin approximation (RSA) give exchange constants that differ by less than 1~meV for each of the first three bonds. In the spin-polarized Ruderman--Kittel--Kasuya--Yosida (RKKY) calculation, allowing the local Sb exchange field to rotate changes $J_1$ by only $-0.10$~meV. Rotating the field alone misses part of the Sb polarization induced at zero applied field (Appendix~\ref{other}).

After conversion to our sign convention, the paramagnetic fit of Woodgate \textit{et al.}~\cite{Woodgate} gives $J_1=-39.9$, $J_2=30.0$, and $J_3=-6.5$~meV. The signs agree with ours, but $|J_1|/J_2$ is 1.33 in the fit and 4.14 in the ordered state with Sb relaxed. The ordered and paramagnetic calculations use different electronic approximations and interaction ranges, so the change in this ratio cannot be attributed to spin disorder alone.

Zhang \textit{et al.}~\cite{Zhang} applied the spin-polarized exchange formula to Wannier bands and used $S=3/2$ in SpinW. Reversing the sign and multiplying by $S^2$ gives $-57.96$, $10.26$, and $-6.80$~meV for the first three couplings between unit spins. Our RKKY values are $-55.52$, $14.25$, and $-8.04$~meV. For $J_1$ the two RKKY values are closer to each other than either is to the inverse-susceptibility result with Sb relaxed.

Both RKKY calculations give two AFM couplings at 8.99~\AA. The difference in magnitude is 1.53~meV per pair of unit spins for the bands and orbital projections of Zhang \textit{et al.}\ and 3.82~meV for ours. With our bands and Sb free to polarize, the inverse susceptibility gives a difference of 4.87~meV.

\begin{table}[!t]
\caption{\label{tab:J}Cr--Cr exchange energies (meV per pair of unit spins) at distance $r$ (\AA). The Free and Fixed columns give the inverse-susceptibility results with Sb moments relaxed and held at zero, respectively. For the RSA, nonlocal field rotations ($B$), and spin-polarized RKKY, the torque on each Sb exchange field vanishes. Both 8.990~\AA\ paths connect sites on the same Cr sublattice.}
\begin{ruledtabular}
\begin{tabular}{crrrrrr}
Bond & $r$ & Free & Fixed & RSA & $B$ & RKKY\\
\hline
1 & 2.730 & $-69.55$ & $-88.71$ & $-87.87$ & $-59.57$ & $-55.52$\\
2 & 4.124 & $16.78$ & $5.88$ & $6.76$ & $15.51$ & $14.25$\\
3 & 4.945 & $-9.69$ & $-16.03$ & $-15.82$ & $-8.40$ & $-8.04$\\
4 & 5.459 & $-1.68$ & $-5.87$ & $-5.80$ & $-0.56$ & $0.87$\\
$11a$ & 8.990 & $-5.62$ & $-5.02$ & $-4.89$ & $-4.45$ & $-4.13$\\
$11b$ & 8.990 & $-0.75$ & $-1.10$ & $-1.16$ & $-0.60$ & $-0.31$\\
\end{tabular}
\end{ruledtabular}
\end{table}

\subsection{Inequivalent exchange paths in the eleventh shell}
\begin{figure}[!tbp]
\includegraphics[width=\columnwidth]{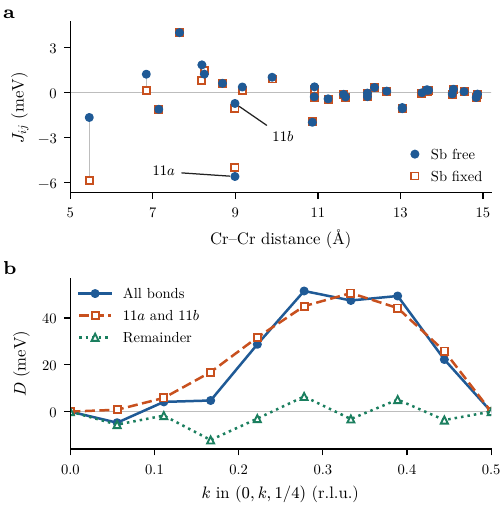}
\caption{\label{fig:ex}Cr--Cr exchange and its contribution to the magnon splitting. (a) Exchange energies beyond the first three shells from the inverse susceptibility. Gray lines join the values for the same bond with the Sb moments relaxed (filled circles) and held at zero (open squares). (b) Difference $D={\cal H}_{AA}-{\cal H}_{BB}$ between the diagonal exchange coefficients along $(0,k,1/4)$ with Sb relaxed. Circles give the total $D$, squares the contribution of paths $11a$ and $11b$ at 8.990~\AA, and triangles the sum over all other bonds. Lines connect calculated points in (b).}
\end{figure}
On sublattice $A$ the translations $(2,1,-1)$ and $(2,1,1)$ represent the two sets of six neighbors at $r=(3a^2+c^2)^{1/2}$. The screw operation interchanges them on $B$. We label the two paths in this shell $11a$ and $11b$. They correspond to $J_{11}$ and $J_{12}$ in Refs.~\onlinecite{Singh,Zhang}, up to a possible reversal of labels. With Sb free to polarize we obtain
\begin{equation}
 \Delta J=J_{11a}-J_{11b}=-4.872~\text{meV}.
 \label{delta_value}
\end{equation}
Holding the Sb moments at zero reduces $|\Delta J|$ to 3.921~meV. The corresponding values for RSA, nonlocal field rotation, and spin-polarized RKKY are 3.72, 3.85, and 3.82~meV.

To compare the energies needed to tilt the two Cr sublattices separately, we calculate $D(\q)=\mathcal H_{AA}(\q)-\mathcal H_{BB}(\q)$. On the plane $(h,0,l)$ the two paths contribute
\begin{align}
 D_{11}(h,0,l)&=g(h,l)\Delta J,\nonumber\\
 g(h,l)&=4\sin(2\pi l)[2\sin(2\pi h)-\sin(4\pi h)].
 \label{harmonic}
\end{align}
Interchanging the two basal coordinates reverses the sign of $D_{11}$. Near the zone center the leading term is proportional to $h^3 l$, so even a large exchange difference produces little splitting there.

When we average over the 3888 wave vectors, the cross terms between different lattice translations cancel. The fraction of the mean square of $D$ that comes from these two paths is
\begin{equation}
 F_{11}=\frac{\sum_{\q}|D_{11}(\q)|^2}{\sum_{\q}|D(\q)|^2}
       =\frac{12|\Delta J|^2}{\langle |D|^2\rangle_{\q}}.
 \label{fraction}
\end{equation}
We find $F_{11}=0.953$. At $(0,1/3,1/4)$ the eleventh shell contributes 50.63~meV to $D$, while all other shells together contribute $-3.15$~meV [Fig.~\ref{fig:ex}(b)]. Replacing the two exchanges by their mean leaves only the negative contribution from the other shells and reverses the order of the circular modes in the static model.

\section{From exchange to transverse excitations}
\subsection{Static and frequency-dependent inverse response}
For two equal spins of length $S$ precessing about opposite equilibrium directions, LSWT gives the positive energies
\begin{equation}
 E_\pm^{\sw}=\frac{\sqrt{({\cal H}_{AA}+{\cal H}_{BB})^2-
  4|{\cal H}_{AB}|^2}\ \pm D}{2S}.
 \label{SW}
\end{equation}
The static $J_{ij}$ give the energy cost of a tilt. For the precession frequencies we take $S=|M_A|/2$ for a spin $g$ factor of two. The difference between the diagonal elements of $\mathcal H$ gives the splitting $|D|/S$. Their sum and the exchange between sublattices determine the mean energy.

For each circular polarization we separate the inverse Cr susceptibility into the Hermitian part that sets the resonance energy and the dissipative part that describes damping. With Sb free to polarize, we write
\begin{equation}
 R_s=\tfrac12(X_s+X_s^\dagger),\qquad
 Y_s=(X_s-X_s^\dagger)/(2i),
 \label{parts}
\end{equation}
where $X_s=X_{\eff,s}(\q,E+i\eta)$ and $s$ labels the circular polarization. The acoustic resonance occurs where the lower eigenvalue of $R_s$ vanishes. The smallest singular value of $X_s$ gives the minimum field strength needed for a unit transverse response of the two Cr sites. With damping, its minimum, the peak of the Cr spectrum $\im\tr\chi_{CC,s}$, and the resonance can occur at different energies. None alone determines the complex pole.

\begin{figure}[!tbp]
\includegraphics[width=\columnwidth]{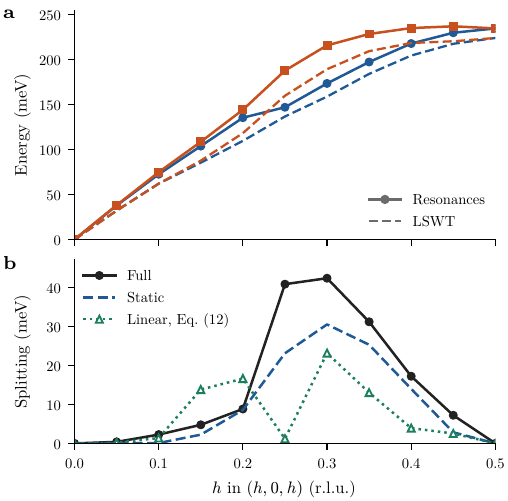}
\caption{\label{fig:branches}Magnon energies and splitting along $\Gamma$--L. (a) Blue and orange denote opposite circular polarizations. Solid lines with symbols show the dynamical resonances determined from Eq.~(\ref{parts}) at $\eta=4$~meV. Dashed lines show the LSWT energies. Spin-rotation symmetry requires both energies to vanish at $\Gamma$. (b) Energy splitting from the full frequency-dependent response (circles), static exchange in LSWT (dashed line), and the low-energy expansion in Eq.~(\ref{lin}) (triangles). The electronic mesh is $80\times80\times40$.}
\end{figure}

At $(0.30,0,0.30)$ LSWT gives energies of 158.9 and 189.5~meV [Eq.~(\ref{SW})]. The frequency dependence of the response raises the lower and upper branches to 173.6 and 216.0~meV, respectively [Fig.~\ref{fig:branches}(a)]. The resonance splitting of 42.4~meV lies between the maximum splittings obtained in LR-TDDFT~\cite{Zhang} and MBPT~\cite{Beida}.

At the same wave vector the Cr spectra peak at 172 and 216~meV, giving a separation of 44~meV compared with about 30~meV in the calculation of Zhang \textit{et al.}~\cite{Zhang} near the same wave vector. In both calculations the peaks lie farther apart than the LSWT branches.

To determine how much of the splitting follows from the low-frequency slope, we expand the inverse response to first order in $E$,
\begin{equation}
 M_C R_+(\q,E)M_C\simeq {\cal H}(\q)-E\,{\cal B}(\q).
 \label{lin}
\end{equation}
We determine $\mathcal B$ from the part of the response that changes sign when the circular polarization reverses. We fit it by least squares from 2 to 16~meV at $\eta=8$~meV, fixing the intercept at $\mathcal H(\q)$ calculated without broadening. For two spins precessing as in LSWT, $\mathcal B=S\,\diag(1,-1)$. The eigenvalues of $\mathcal B^{-1}\mathcal H$ have opposite signs away from the zone center. Their magnitudes give the two mode energies in this approximation.

At $h=0.30$ the diagonal elements of $\mathcal B$ are 1.290 and $-1.355$, compared with $\pm1.524$ for precession in LSWT. The linear approximation gives 188.8 and 212.0~meV. It reproduces the upper resonance closely but overestimates the lower energy, reducing the splitting to 23.2~meV. Varying the fitting window from 8 to 24~meV and $\eta$ from 4 to 15~meV gives splittings of 20 to 28~meV. The increase over the LSWT splitting therefore comes from the nonlinear frequency dependence of the inverse response.

At $h=0.20$ and $\eta=4$~meV the mode with the higher resonance energy has the lower spectral peak energy. The modes with resonances at 135.5 and 144.3~meV peak at 134 and 132~meV, respectively, in the Cr spectra.

\begin{figure*}[t!]
\includegraphics[width=\textwidth]{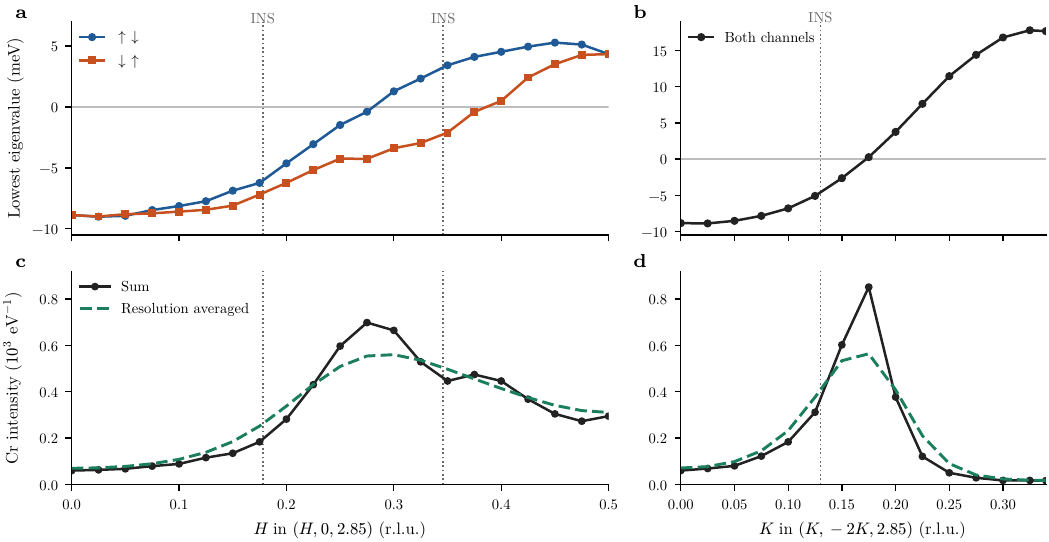}
\caption{\label{neutron}Constant-energy scans at 180~meV along $(H,0,2.85)$ (left) and $(K,-2K,2.85)$ (right). (a) and (b) Lowest eigenvalue of the Hermitian part of the inverse Cr susceptibility for each circular polarization. The zeros locate the two resonances in (a). The two modes coincide in (b). (c) and (d) Sum of the two circular Cr intensities, including interference between Cr sites, before (solid) and after (dashed) Gaussian averaging over energy and longitudinal momentum. Vertical dotted lines mark the INS peak positions estimated from the fitted curves in Fig.~3 of Ref.~\onlinecite{Singh}. The electronic mesh is $80\times80\times40$ and $\eta=4$~meV.}
\end{figure*}

\subsection{Comparison with the short-range spin Hamiltonian}
Singh \textit{et al.}~\cite{Singh} used $S=3/2$, a vanishing $J_{11}$, and $|J_{12}|=1.8(4)$~meV in spin-operator units. For pairs counted once, multiplying by $S^2$ gives an exchange difference for unit spins of $4.05\pm0.90$~meV. Both the inverse susceptibility with Sb free to polarize and spin-polarized RKKY give $\lvert\Delta J\rvert$ in this interval. The splitting alone cannot distinguish the two calculations or fix the sign of either exchange.

With the central value of the fitted exchange difference, Eqs.~(\ref{harmonic}) and (\ref{SW}) give the splitting along $(h,0,h)$ independently of the common dispersion,
\begin{equation}
 \Delta E_{11}=4S|J_{12}^{\rm spin}|\,
  |\sin(2\pi h)[2\sin(2\pi h)-\sin(4\pi h)]|.
 \label{short}
\end{equation}
Its maximum is 25.6~meV at $h=\arccos(-1/3)/(2\pi)=0.3041$. This agrees with the model estimate of 27(2)~meV in Ref.~\onlinecite{Singh}. Equation~(\ref{short}) gives 13.5~meV at $h=0.20$ measured from $\Gamma$ and 25.6~meV at a distance of 0.20 from L. We therefore compare the calculated and measured peak positions directly in the reciprocal coordinates of the constant-energy neutron scans.
\section{Comparison with neutron scattering}

\subsection{Positions of the two branches at 180 meV}
Neutrons scatter from both Cr sites, and the two amplitudes interfere. In our cell Fourier convention the intensity in circular channel $s$ is proportional to
\begin{equation}
 I_s(\Q,E)=\im[v^\dagger X_s^{-1}v],\qquad
 v=(1,e^{i\pi L})^T ,
 \label{intensity}
\end{equation}
where $\Q=\q+(0,0,3)$ in reciprocal coordinates and $L$ is its third component. We set the two Cr form factors to unity and omit direct Sb scattering and the neutron polarization factor. Sb still enters the response through Eq.~(\ref{schur}).

We estimated the individual peak positions from fits to the published curves in Figs.~3(c) and 3(d) of Ref.~\onlinecite{Singh}. Along $(H,0,2.85)$ the centers near $H=0.178$ and 0.346 reproduce the reported separation of $0.17(1)$~r.l.u. The perpendicular cut has one peak near $K=0.13$. The individual positions are less precise than the reported separation.

The calculated Cr intensities at 180~meV peak at $H=0.275$ and 0.375 on the sampled grid. Interpolation places the resonances at 0.281 and 0.386 [Fig.~\ref{neutron}(a)]. Along $(K,-2K,2.85)$ the two modes coincide at $K=0.173$. Both calculated $H$ peaks lie too far from the zone center, particularly the inner one. Along $K$ the branches coincide, so the displacement reflects an underestimate of the common magnon energy at the measured wave vector.

\subsection{Separating the common dispersion from the splitting}
At the measured perpendicular peak, $K=0.13$, the calculated resonance energy is 140.6~meV. Scaling all energies by $180/140.6$ brings this resonance to the measured energy but moves the two $H$ crossings to $H=0.210$ and 0.248. Their separation falls from 0.105 to 0.038~r.l.u. Varying the assumed peak position $K$ from 0.125 to 0.135 gives separations of 0.028 to 0.049~r.l.u. Matching the perpendicular crossing thus worsens the agreement with the measured separation.

Varying $\Delta J$ at fixed mean exchange $(J_{11a}+J_{11b})/2$ changes the Hermitian part of the inverse susceptibility by
\begin{equation}
 \delta R_s(h,0,l)=\frac{g(h,l)\,\delta\Delta J}{2|M_A|^2}
 \begin{pmatrix}1&0\\0&-1\end{pmatrix}.
 \label{counter}
\end{equation}
This correction vanishes by symmetry on the perpendicular cut. We held the other matrix elements and the frequency dependence fixed. At each estimated peak position we solved $\det(R_s+\delta R_s)=0$, following the same mode as we varied the exchange.

Fitting the inner peak requires a change of about $-50$~meV in $\Delta J$, whereas the outer peak requires $+6$~meV. The large correction at the inner peak arises in part because $|g|$ is small there. Shifting either peak by 0.01~r.l.u. in either direction leaves the signs unchanged, so no single $\Delta J$ fits both positions. These shifts are model estimates, since a broad spectral maximum need not coincide with a resonance.

To vary the energy scale and $\Delta J$ together, we replaced $R_s(\q,E)$ by $R_s(\q,E/\lambda)+\delta R_s(\q)$ and required a resonance at each of the two estimated $H$ positions at 180~meV. These two conditions give $\lambda=1.315$ and $\delta\Delta J=-11.3$~meV at $\eta=4$~meV. On the original energy scale the required change exceeds twice the calculated magnitude of $\Delta J$.

The same fit places the perpendicular crossing at $K=0.125$, close to the measured peak near 0.13. Along the hexagonal axis $g$ vanishes, so only the energy rescaling affects the dispersion. It moves the Cr peak at A from 166 to 218~meV, well above the observed axial bandwidth of about 180~meV~\cite{Singh}. Shifting each fitted $H$ position independently by $0$ or $\pm0.01$~r.l.u. gives axial peak energies of 209--229~meV across the nine combinations.

\subsection{Anisotropy of the common dispersion}
The two circular modes are degenerate along both principal axes of the 130~meV INS contour~\cite{Singh}, so the two radii measure the anisotropy of the common dispersion. From the resonances along $\Gamma$--M and $\Gamma$--A we obtain the radii $q_\parallel$ and $q_c$, respectively, and compare $E/q_\alpha$ with the slopes inferred from the experimental ellipse. For a linear cone this ratio is $\hbar$ times the group velocity. Otherwise it gives the average slope from the zone center to the measured point.

\begin{table}[!t]
\caption{\label{axes}Dispersion along the principal axes. The first two rows give $E/q_\alpha$ in meV\,\AA\ at 130~meV. The last gives the Cr spectral peak at A in meV, compared with the approximate axial bandwidth. The adjusted energies are fitted to the two $H$ positions at 180~meV. We use $\eta=4$~meV and the $80\times80\times40$ electronic mesh.}
\begin{ruledtabular}
\begin{tabular}{lrrr}
 & Calculated & Adjusted & INS~\cite{Singh}\\
\hline
$\Gamma$--M & 325 & 429 & $408(9)$\\
$\Gamma$--A & 414 & 594 & $386(2)$\\
A & 166 & 218 & $\sim 180$\\
\end{tabular}
\end{ruledtabular}
\end{table}

The calculated 130~meV contour extends farther in the basal plane than along the hexagonal axis. In experiment the longer axis is along $c$ (Table~\ref{axes}). At the experimental radii $q_\alpha=130~\mathrm{meV}/(\hbar v_\alpha)$, the calculated basal and axial energies are 105 and 135~meV, respectively, compared with 105 and 138~meV on the coarser mesh. The basal mode accounts for most of the error in the anisotropy. Changing the exchange difference in Eq.~(\ref{harmonic}) cannot correct it because its contribution vanishes along both axes.

\subsection{Damping and resolution}
The calculated doublet is less pronounced than the measured one. At $\eta=4$~meV the outer maximum of the summed circular intensities is only 6\% above the preceding minimum. The contrast falls below 1\% at $\eta=8$~meV.

To estimate the effect of instrumental resolution, we convolved the sum with independent Gaussians of full widths at half maximum 0.191~\AA$^{-1}$ in momentum and 20~meV in energy, as reported in Ref.~\onlinecite{Singh}. Momentum averaging alone merges the peaks, as does averaging over both energy and momentum [Fig.~\ref{neutron}(c)]. This estimate neglects the experimental integration windows and any correlation between energy and momentum in the resolution function.

Reducing $Y_s$ by a factor of four at 180~meV with $R_s$ fixed produces two distinct maxima. Momentum averaging with the same Gaussian still merges the two maxima. We vary $Y_s$ independently of $R_s$ only at this energy because causality relates their frequency dependences.

For an isolated, weakly damped mode, the normalized eigenvector $u_s$ gives the relative amplitudes and phases of the two Cr moments at resonance. The energy half-width is approximately
\begin{equation}
 \gamma_s=\frac{|u_s^\dagger Y_s u_s|}{
             |u_s^\dagger(\partial_E R_s)u_s|}.
 \label{gamma}
\end{equation}
At $(0.30,0,0.30)$ the estimated half-widths are 16 and 22~meV for $\eta=4$~meV. Reducing the broadening to 2~meV gives 13 and 20~meV, or 9 and 27~meV on the $40^3$ mesh. The half-widths are more sensitive to sampling and broadening than the resonance separation. We therefore cannot extract reliable intrinsic lifetimes or account for the coherence seen by INS.

\section{Dependence on band filling}
Biniskos \textit{et al.}~\cite{Biniskos} obtained better agreement with the measured axial dispersion by applying a Fermi-level shift of about $-34$~meV~\cite{Beida}.

To determine how band filling affects the neutron doublet, we vary the chemical potential $\mu$ about its neutral value at fixed crystal structure and spin-polarized Hamiltonian. At each filling we recalculate the site moments, contact terms, and the static and retarded responses. At zero temperature the change in the contour integral comes from the residues of states between the two chemical potentials. The four-site inverse susceptibility satisfies the uniform-rotation identity to within $10^{-8}$~eV throughout the scan.

\begin{figure*}[t]
\includegraphics[width=\textwidth]{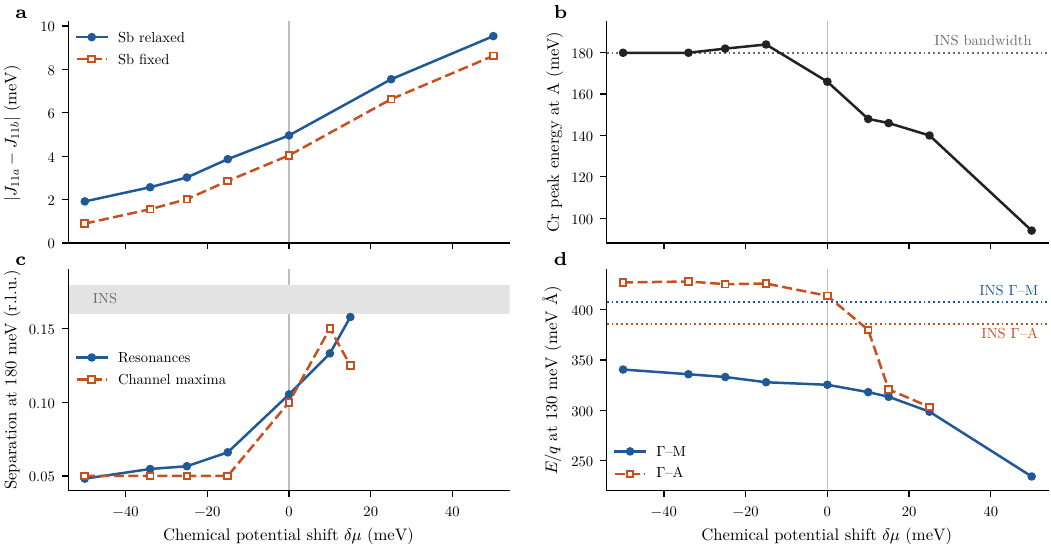}
\caption{\label{popfig}Effect of a chemical-potential shift $\delta\mu$ at zero electronic temperature. (a) Magnitude of the exchange difference between the two 8.99~\AA\ bonds with Sb moments relaxed or held at zero, on the $18\times18\times24$ electronic mesh. (b) Cr spectral peak energy at A. (c) Momentum separation at 180~meV along $(H,0,2.85)$ between resonances (circles) and between maxima of the two circular intensities (squares). Squares appear only when both maxima lie within the scan and both resonances are present. (d) Energy transfer divided by the basal and axial radii of the 130~meV contour. Horizontal dotted lines show the INS values in (b) and (d). The shaded band in (c) gives the measured peak separation and uncertainty from Ref.~\onlinecite{Singh}. Panels (b)--(d) use the $80\times80\times40$ mesh and $\eta=4$~meV.}
\end{figure*}

\subsection{Static exchange and orbital population}
A shift of $-34$~meV removes 0.0268 electrons per CrSb formula unit on the $80\times80\times40$ mesh used for the INS spectra. The projected Cr $3d$ states account for about 76\% of the electron loss, yet the Cr moment changes by less than $0.001\,\mu_{\mathrm B}$.

On the $18\times18\times24$ electronic mesh, with the $\q$ mesh held fixed, the same shift changes $J_1$ from $-72.5$ to $-88.2$~meV. For the two 8.99~\AA\ bonds, $|\Delta J|$ falls from 4.96 to 2.57~meV. The stronger interplane AFM coupling tends to raise the axial magnon energy, while the smaller exchange difference reduces the splitting.

Devaraj \textit{et al.}~\cite{Devaraj} relate the electronic spin splitting to the rotated octahedral coordination in the NiAs structure. This rotation also distinguishes the two exchange paths at 8.99~\AA. Only one passes through an Sb site~\cite{Zhang}. The separation of the curves for relaxed and fixed Sb moments in Fig.~\ref{popfig}(a) measures the contribution of the induced Sb polarization to $|\Delta J|$.

Our fixed-band calculation isolates the change in occupation. Chemical substitution can also alter the hopping, local exchange fields, and the symmetry that enforces the nodal directions, as discussed for defects in Ref.~\onlinecite{Devaraj}.

\subsection{Comparison with neutron spectra}
For $\delta\mu=-34$~meV and $\eta=4$~meV, the Cr peak at A moves from 166 to 180~meV (Table~\ref{fill}), in agreement with the axial bandwidth reported by Singh \textit{et al.}~\cite{Singh}. Along $(H,0,2.85)$ the momentum separation at 180~meV falls from 0.105 to 0.055~r.l.u., compared with the measured 0.17(1)~r.l.u. Most of the reduction comes from the inward shift of the outer resonance. The inner crossing shifts by only 0.006~r.l.u. and remains far from the measured peak. On the perpendicular scan the resonance moves from 0.173 to 0.163~r.l.u., closer to the measured 0.13.

\begin{table}[!htbp]
\caption{\label{fill}Band filling and spin response for selected chemical-potential shifts. $\delta n$ is the change in electrons per CrSb formula unit. $E_A$ is the Cr peak energy at A. The two resonances differ in energy by $\Delta E$ at $(0.30,0,0.30)$ and in momentum by $\Delta H$ along $(H,0,2.85)$ at 180~meV. The mesh is $80\times80\times40$ and $\eta=4$~meV.}
\begin{ruledtabular}
\begin{tabular}{rrrrr}
$\delta\mu$ (meV) & $\delta n$ & $E_A$ (meV) & $\Delta E$ (meV) & $\Delta H$ (r.l.u.)\\
\hline
\(-50\) & \(-0.0330\) & 180 & 21.8 & \(0.048\) \\
\(-34\) & \(-0.0268\) & 180 & 24.3 & \(0.055\) \\
\(-25\) & \(-0.0223\) & 182 & 26.4 & \(0.057\) \\
\(-15\) & \(-0.0163\) & 184 & 29.4 & \(0.066\) \\
\(0\) & \(0\) & 166 & 42.4 & \(0.105\) \\
\(+10\) & \(+0.0151\) & 148 & 50.0 & \(0.133\) \\
\(+15\) & \(+0.0223\) & 146 & 55.6 & \(0.158\) \\
\(+25\) & \(+0.0402\) & 140 & 65.8 & \(\text{---}\) \\
\(+50\) & \(+0.0897\) & 94 & 87.7 & \(\text{---}\) \\
\end{tabular}
\end{ruledtabular}
\end{table}

At $(0.30,0,0.30)$ the $-34$~meV shift raises the lower resonance from 173.6 to 190.4~meV but moves the upper one only from 216.0 to 214.7~meV. The dissipative part of the inverse susceptibility, $|u_s^\dagger Y_s u_s|$ in Eq.~(\ref{gamma}), falls from 58 to 37~meV for the upper mode and from 30 to 25~meV for the lower mode. The corresponding half-widths are about 18 and 16~meV at the shifted filling. Despite the reduced damping, the resonances are now closer in energy and the resolution-averaged intensity at 180~meV still has only one maximum.

On the 130~meV contour, the $-34$~meV shift changes the basal slope $E/q_\parallel$ from 325 to 336~meV\,\AA\ and the axial slope $E/q_c$ from 414 to 428~meV\,\AA. The experiment gives 408(9) and 386(2)~meV\,\AA\ for the two slopes~\cite{Singh}. The axial slope remains larger than the basal slope, opposite to the measured anisotropy.

Raising the chemical potential by 10~meV brings the axial slope close to experiment while further reducing the basal one. At $+15$~meV the two crossings at 180~meV are separated by 0.158~r.l.u., but their midpoint is 0.371 compared with approximately 0.262 for the fitted neutron peaks. The Cr peak energy at A drops to 146~meV. At $+25$~meV the outer branch has no resonance at 180~meV on $0\le H\le1/2$. Adding electrons increases the static splitting but moves the calculated doublet away from the zone center and lowers the axial bandwidth.

\section{Testing static exchange corrections}
To test whether static exchange can reproduce both the 130~meV contour and the 180~meV doublet, we add a real, frequency-independent correction $\delta{\cal H}$ to the exchange matrix. The inverse susceptibility becomes
\begin{equation}
 X_s^{\rm test}(\q,z)=X_s(\q,z)
            +M_C^{-1}\delta{\cal H}(\q)M_C^{-1}.
 \label{corrected_inverse}
\end{equation}
Symmetry-equivalent Cr bonds receive the same correction to $J_{ij}$ in Eq.~(\ref{J}). A uniform rotation at $\q=0$ still costs no energy. The frequency dependence and the dissipative part of the inverse susceptibility remain unchanged.

\subsection{Short-range exchange}
We first determine $\delta J_1$ and $\delta J_2$ by requiring a resonance at each of the two radii measured at 130~meV. At $\eta=4$~meV on the $80\times80\times40$ mesh the corrections are $+5.6$ and $+10.0$~meV per pair of unit spins, respectively. The stronger FM in-plane exchange hardens the basal mode while the weaker interplane AFM exchange softens the axial mode at the measured radii.

The predicted crossing on the perpendicular 180~meV cut moves from $K=0.173$ to 0.141, towards the measured 0.130. On the $H$ scan the momentum separation decreases from 0.105 to 0.046~r.l.u. Repeating the fit on the $40^3$ mesh gives a separation of about 0.048~r.l.u.

The energy at A cannot determine $J_1$ and $J_3$ separately. Both bonds connect antiparallel planes with the same vertical displacement and enter the dispersion along $\Gamma$--A only through $2J_1+12J_3$, while the in-plane exchange $J_2$ drops out.

Fitting the two radii, the energy at A, and both $H$ positions by varying $J_1$--$J_4$ and $\Delta J$ requires $\delta J_1=-181$~meV and $\delta(J_{11a}-J_{11b})=-28$~meV. The Cr spectra at $(0.30,0,0.30)$ then give a peak separation of 100~meV, well above our unadjusted value and the results of LR-TDDFT and MBPT~\cite{Zhang,Beida}.

\subsection{Extended exchange and the neutron line shape}
We next vary the exchanges in the first ten shells and the mean of the two 8.99~\AA\ couplings, keeping their difference fixed. The fit includes the two radii, the energy at A, and all three crossing positions at 180~meV. At resonance the lower eigenvalue of the Hermitian part of $M_C X_s^{\rm test} M_C$ vanishes. We minimize the sum of its squared values at these six points plus $0.08^2\sum_b(\delta J_b)^2$. The second term limits the changes in the exchange constants. Both terms have units of meV$^2$.

The fitted resonances lie at $H=0.178$ and 0.346 on one cut and coincide at $K=0.129$ on the perpendicular cut. At A the fitted resonance is at 180~meV, but the Cr spectrum peaks at 168~meV. The ordered state remains stable against small rotations on the $18\times18\times12$ mesh.

The fit requires shifts of up to 13~meV among the first ten shells and $-21.5$~meV in the mean of the two 8.99~\AA\ bonds. Several shifts are large compared with the individual exchanges calculated from the electronic structure.

Allowing $\Delta J$ to vary barely affects the fitted neutron crossings. At $(0.30,0,0.30)$ along $\Gamma$--L the predicted energy splitting nevertheless increases from 32 to 70~meV. For comparison, the peaks of the unadjusted Cr spectra are 44~meV apart, and LR-TDDFT gives about 30~meV at nearly the same momentum~\cite{Zhang}.

\begin{figure}[!tbp]
\includegraphics[width=\columnwidth]{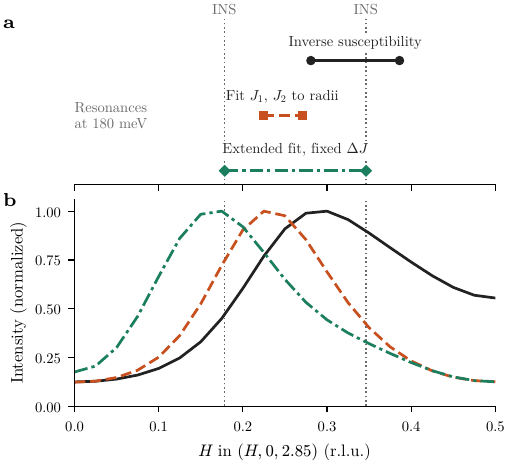}
\caption{\label{tests_ex}Effect of static exchange corrections on the 180~meV neutron scan along $(H,0,2.85)$. (a) Resonance positions from the uncorrected inverse susceptibility (circles), the fit of $J_1$ and $J_2$ to the radii of the 130~meV contour (squares), and the extended fit at fixed $\Delta J$ (diamonds). The extended fit includes both $H$ positions. Vertical dotted lines mark the peak centers estimated from Ref.~\onlinecite{Singh}. (b) Summed intensities after convolution with independent Gaussians of full widths at half maximum 20~meV in energy and $0.191~\text{\AA}^{-1}$ in momentum. Both panels use the same colors and line styles. Each curve is normalized to its maximum.}
\end{figure}

Although the fit reproduces the crossing positions, Gaussian averaging leaves only one intensity maximum at 180~meV on both meshes for $\eta=4$ and 8~meV [Fig.~\ref{tests_ex}(b)]. The peaks remain unresolved as we vary the correlation coefficient between longitudinal momentum and energy in the Gaussian resolution model from $-0.9$ to $0.9$ in steps of 0.3.

For some fits and resolution parameters, two maxima reappear when we reduce the dissipative part of the inverse susceptibility by a factor of four at the scan energy alone, keeping the Hermitian part fixed. Quantitative comparison with the SEQUOIA neutron intensities~\cite{SeqData} requires the experimental bin widths, background, and instrumental resolution.

\subsection{Independent comparison at the RIXS wave vector}
The RIXS measurement of Biniskos \textit{et al.}~\cite{Biniskos} at $(0.27,0,0.25)$ tests the fitted exchanges away from the neutron cuts. We calculated the response there on eight shifted $100\times30\times20$ meshes, each containing both $\kvec$ and $\kvec+\q$. Before any exchange correction, the two Cr spectra at $\eta=4$~meV peak at 152 and 202~meV. The corresponding resonance energies are 154 and 201~meV. Using four meshes gives peaks at 150 and 204~meV. The lower peak agrees with the RIXS feature near 150~meV~\cite{Beida,Biniskos}. Its position does not constrain the intensity of the upper mode.

With $\Delta J$ fixed, the extended fit to INS shifts the Cr peaks to 210 and 256~meV, both well above the observed RIXS feature. Allowing $\Delta J$ to vary brings the lower peak down to 170~meV.

At $(0.28,0,0.28)$ the unadjusted Cr spectra peak at 166 and 212~meV. The separation is 46~meV, compared with about 52~meV in the MBPT calculation of Beida \textit{et al.}~\cite{Beida}. At A the Cr peak lies at 164--168~meV on the two meshes, close to the MBPT result of 162~meV.

\section{Electronic temperature and the RIXS spectra}
\subsection{Temperature and electron number}
The axial bandwidths inferred from RIXS and INS differ by about 40~meV~\cite{Singh,Beida,Biniskos}. Since the measurements were made at different temperatures~\cite{Singh,Biniskos}, we examine the effect of thermal broadening at fixed electron number. A rapid variation in the density of states near the Fermi energy can shift the chemical potential as the occupations broaden.

We determine $\mu(T_e)$ from the Fermi--Dirac occupations of the same bands at 38 electrons per cell. At $T_e=5$ and 300~K we recalculate the site moments, contact terms, and all four response functions in Eq.~(\ref{bubble}). Only the occupations depend explicitly on temperature. We hold the potential, lattice, and magnetic order fixed and neglect thermal fluctuations of the Cr moments.

\begin{table}[!t]
\caption{\label{tebond}Exchange from the inverse susceptibility with Sb relaxed, in meV per pair. The electronic mesh is $36\times36\times24$ and the $\q$ mesh is $18\times18\times12$. $\delta\mu$ is measured in meV from the neutral zero-temperature value on this mesh. $\delta n$ is in electrons per formula unit. The last two rows have the same chemical potential. Paper~II uses the same four $T_e=0$ exchange matrices for the paramagnetic susceptibility.}
\begin{ruledtabular}
\begin{tabular}{rrrrrrr}
$T_e$ (K)&$\delta\mu$&$\delta n$&$J_1$&$J_2$&$J_3$&$\Delta J$\\
\hline
0 & $-34.0$ & $-0.0279$ & $-87.16$&17.28&$-9.58$&$-2.91$\\
0 & 0 & 0 & $-69.55$&16.78&$-9.69$&$-4.87$\\
0 & $+15.0$ & $+0.0226$ & $-53.88$&17.70&$-9.05$&$-6.27$\\
5 & $+0.2$ & 0 & $-69.74$&16.98&$-9.55$&$-4.92$\\
0 & $-16.3$ & $-0.0198$ & $-84.17$&16.38&$-10.05$&$-3.57$\\
300 & $-16.3$ & 0 & $-68.91$&17.88&$-9.16$&$-4.69$\\
\end{tabular}
\end{ruledtabular}
\end{table}

At fixed electron number, raising the electronic temperature to 300~K lowers $\mu$ by 16.3~meV on the mesh used for the exchange calculation. The same decrease in $\mu$ at zero temperature removes 0.0198 electrons per formula unit and strengthens the nearest interplane AFM coupling by 14.6~meV. On heating, states populated above $\mu$ largely compensate for the loss of occupation below it in the exchange integrals. As a result, $|J_1|$ decreases by only 0.65~meV and $|\Delta J|$ remains near its neutral zero-temperature value. Removing electrons at zero temperature appreciably reduces $|\Delta J|$ (Table~\ref{tebond}).

\subsection{Axial dispersion}
Biniskos \textit{et al.}~\cite{Biniskos,BinData} measured the axial dispersion at seven wave vectors $(0,0,L)$ from $L=0.300$ to 0.450 in steps of 0.025. The fitted energies increase from 108.4 to 132.7~meV. Since the scan stops short of A, the quoted axial bandwidth of 140~meV is an estimate.

Using the J\"ulich implementation of the Korringa--Kohn--Rostoker method (JuKKR), Biniskos \textit{et al.}~\cite{Biniskos,BinData} obtained a spin-wave energy of 100.9~meV at A for the self-consistent Fermi energy and 123.1~meV for a shift of $-34.0$~meV. The rms deviation at the seven measured wave vectors falls from 25.8 to 6.7~meV. A shift of $-68.0$~meV reduces the rms deviation to 6.2~meV but reverses the sign of the mean error.

Our zero-temperature static exchange gives higher axial spin-wave energies than unshifted JuKKR. At the four wave vectors common to the calculation and experiment ($L=0.30,0.35,0.40,0.45$), the rms deviation of Eq.~(\ref{SW}) increases from 1.5 to 10.1~meV upon lowering $\mu$ by 34~meV. For the peaks in the Cr spin spectra the error increases from 31.6 to 43.3~meV on the same $80\times80\times40$ mesh. Lowering $\mu$ hardens the axial mode in both calculations. This improves the JuKKR result because the unshifted energies lie below all seven measured peaks, but it increases the error for our bands. The small error of our unshifted static model depends on the electronic mesh (Appendix~\ref{axcheck}).

\begin{figure*}[!t]
\includegraphics[width=\textwidth]{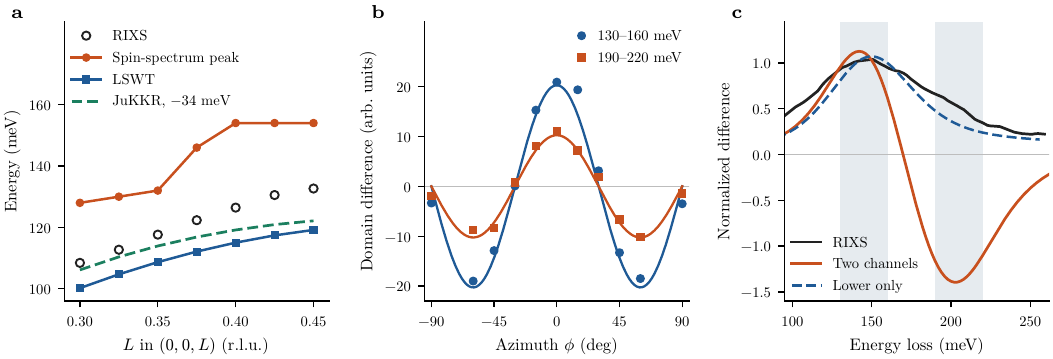}
\caption{\label{fig:cd}Axial magnon dispersion and magnetic circular dichroism in RIXS. (a) Measured peak energies~\cite{BinData} (open circles) and JuKKR spin waves for a Fermi-level shift of $-34$~meV (dashed line). For the neutral bands at $T_e=300$~K, filled circles give the peak of the resolution-averaged sum of the two Cr $3d$ spin spectra and squares give the LSWT energies from Eq.~(\ref{SW}). (b) Half the difference in magnetic circular dichroism between domains [Eq.~(\ref{domain})], averaged over the indicated energy-loss intervals. The fits are proportional to $\cos(3\phi)$. (c) Measured difference (black), averaged over $\phi=0,\pm60^\circ$ after correcting for the sign of $\cos(3\phi)$. The solid orange curve gives the calculated difference between circular spectra. The dashed blue curve retains only the lower mode. Each curve in (c) is divided by its mean over 130--160~meV. Shading marks the integration intervals in Eq.~(\ref{ratiocd}).}
\end{figure*}

For comparison with RIXS at the experimental temperature, we project the spin operator onto the five $3d$ orbitals of each Cr atom. The applied field acts on these orbitals and we measure their spin response. All four induced exchange fields can still vary in amplitude. For positive energy loss the spin contribution in channel $s$ is
\begin{equation}
 {\cal S}_{s}(\Q,E)=
 \frac{\im[v^\dagger\chi_{dd,s}(\q,E+i\eta)v]}
 {1-\exp[-E/(k_{\rm B}T_e)]},
 \label{spinprobe}
\end{equation}
where $v$ is the two-site phase vector of Eq.~(\ref{intensity}) evaluated at the x-ray momentum transfer. Here $\chi_{dd}$ is the response of the two Cr $3d$ spins to fields acting on these orbitals. We convolve each spectrum with a Gaussian of full width 32.5~meV~\cite{Biniskos} and denote the result by $\overline{\mathcal S}_s$. We use $\eta=4$~meV unless stated otherwise.

At the seven axial wave vectors, the rms error in the peak energy of $\sum_s\overline{\mathcal S}_s$ falls from 35.3 to 21.4~meV between 5 and 300~K on a $200\times60\times40$ electronic mesh. At 300~K the LSWT energies lie on average 10.5~meV below the measured peaks, while the maxima of the resolution-averaged spin spectra lie 21.0~meV above them [Fig.~\ref{fig:cd}(a)].

\subsection{Sign of the magnetic circular dichroism}
To isolate the magnetic dichroism we use the RIXS spectra for both photon helicities and both AFM domains~\cite{BinData}. Let $I_{p,d}$ denote the measured intensity for photon polarization $p=L,R$ and domain $d=A,B$. The part that changes sign on reversing either the helicity or the domain is
\begin{equation}
 D_\phi(E)=\tfrac12[(I_{L,A}-I_{R,A})-(I_{L,B}-I_{R,B})].
 \label{domain}
\end{equation}
This difference cancels any background common to the two domains. The elastic tail would distort the energy dependence of the dichroism if we normalized it by the total intensity.

At $\phi=0$ the momentum transfer is $(0.27,0,0.25)$. Rotating the crystal by $\pm60^\circ$ interchanges the circular modes. We average $D_0$, $-D_{60^\circ}$ and $-D_{-60^\circ}$ to obtain $\overline D$. A sign reversal between the two peak regions would give a negative ratio of the integrated dichroic signals,
\begin{equation}
 {\cal R}=\frac{\int_{190}^{220}\overline D(E)\,dE}
                   {\int_{130}^{160}\overline D(E)\,dE},
 \label{ratiocd}
\end{equation}
where energies are in meV. This ratio is independent of the choice of domain label and of an overall polarization factor.

The measured $\cos(3\phi)$ component has the same sign in both intervals [Fig.~\ref{fig:cd}(b)]. We obtain $\mathcal R=+0.51$ from the combined spectra and $+0.53$ and $+0.50$ from the individual domains. A fit to all eleven azimuths yields $+0.51$. Subtracting a constant background estimated from 300--400~meV lowers the ratio to $+0.45$. The spread measures sensitivity to the angular fit and background subtraction. The statistical uncertainty remains undetermined.

We assume a local scattering operator linear in the Cr spin, with the same isotropic magnetic amplitude on both sites. At fixed geometry the intensity difference between opposite photon helicities is then proportional to $\overline{\mathcal S}_0-\overline{\mathcal S}_1$~\cite{Biniskos,Haverkort}. The indices label the lower and upper circular channels at $\phi=0$. At 300~K the convolved spectra peak at 150 and 196~meV. Their difference changes sign at 170~meV despite the experimental broadening, giving $\mathcal R=-1.30$ [Fig.~\ref{fig:cd}(c)].

Replacing the $3d$ spin by the total Cr spin leaves the ratio unchanged at $-1.30$. With the $3d$ spin, increasing the broadening to $\eta=8$ and 15~meV changes the ratio to $-1.36$ and $-1.49$, respectively.

To test whether a weaker upper mode could account for the measured sign, we retain a fraction $r$ of its calculated weight and evaluate $\overline{\mathcal S}_0-r\overline{\mathcal S}_1$. The integral over the higher energy interval vanishes at $r=0.33$. For $0\le r\le1$ the maximum ratio is $+0.335$ at $r=0$. Even complete suppression of the upper mode leaves the ratio below the measured value.
\begin{table}[!tbp]
\caption{\label{testmatrix}Dichroic spectral matrices for the two Cr sites at $(0.27,0,0.25)$ and 300~K, in eV$^{-1}$. We use the cell Fourier convention, a 32.5~meV Gaussian full width and $\eta=4$~meV. The two off-diagonal elements are complex conjugates.}
\begin{ruledtabular}
\begin{tabular}{lrrrr}
Window (meV)&$D_{AA}$&$D_{BB}$&$\mathrm{Re}\,D_{AB}$&$\mathrm{Im}\,D_{AB}$\\
\hline
130--160 & 173.15 & $-70.09$ & $-18.58$ & 18.58\\
190--220 & 45.82 & $-167.72$ & 19.87 & $-19.87$\\
\end{tabular}
\end{ruledtabular}
\end{table}

\subsection{Interference between the two Cr sites}
The two circular modes have most of their weight on different Cr sites. Changing the relative scattering amplitudes on the two sites affects both the mode intensities and the interference between sites. To keep these contributions separate in Eq.~(\ref{spinprobe}), we use the full spectral matrix $(\chi_{dd,s}-\chi_{dd,s}^\dagger)/(2i)$ in place of the imaginary part of the summed response.

We include the thermal factor and convolve both circular spectra with the experimental resolution. The difference between their spectral matrices, averaged over the lower and upper energy intervals, gives $D_{\rm lo}$ and $D_{\rm hi}$, respectively. A single pair of complex Cr scattering amplitudes $u$ can give the ratio $\mathcal R$ only if
\begin{equation}
 u^\dagger(D_{\rm hi}-\mathcal R D_{\rm lo})u=0,
 \qquad u^\dagger D_{\rm lo}u\ne0.
 \label{criterion}
\end{equation}
Here $u$ includes the phases due to the positions of the two Cr atoms. The relative magnitude and phase of the two amplitudes are arbitrary but must be the same for both energy intervals and both polarizations.

At the measured ratio of 0.512, both eigenvalues of the matrix in Eq.~(\ref{criterion}) are negative, $-148.2$ and $-26.5$~eV$^{-1}$ (Table~\ref{testmatrix}). The left side of Eq.~(\ref{criterion}) is then negative for any nonzero $u$. Adding intensities with positive weights preserves this sign. Interference between the two Cr sites therefore cannot explain the measured ratio.

The determinant vanishes at ratios of 0.317 and 2.082. Varying the relative phase or strength of the two Cr amplitudes cannot produce a ratio between these limits. At $\eta=8$ and 15~meV the corresponding excluded ranges are $(0.366,1.926)$ and $(0.447,1.722)$, respectively.

These bounds apply when the two circular spectra enter with opposite signs and the same relative site amplitudes. Different linewidths~\cite{Biniskos} or orbital- and polarization-dependent resonant amplitudes could change the result. The measured dichroism alone does not determine the separation of the two poles.

\section{Conclusions}
On the sampled mesh, the two inequivalent Cr--Cr paths at 8.99~\AA\ account for 95\% of the mean-square difference between the static energies needed to tilt the two sublattices separately. Both couplings are AFM. Their difference in magnitude, 4.87~meV per pair of unit spins, agrees with the neutron estimate of $4.05\pm0.90$~meV. The neutron splitting constrains this difference much more closely than either coupling separately.

The Sb polarization induced by a relative tilt of the Cr moments increases $|\Delta J|$ by about one quarter, weakens the nearest interplane AFM exchange by 19.16~meV, and strengthens the FM in-plane coupling by 10.90~meV.

At $(0.30,0,0.30)$ the dynamical response increases the energy splitting from the LSWT value of 30.5~meV to 42.4~meV. In the 180~meV scan the calculated resonances are only 0.105~r.l.u. apart, compared with 0.17(1)~r.l.u. between the neutron peaks. Both the inner branch and the single peak on the perpendicular cut lie too far from the zone center. By symmetry, varying $\Delta J$ at fixed mean exchange leaves the perpendicular peak unchanged.

In the fixed-band calculation, removing 0.027 electrons per formula unit reproduces the axial bandwidth measured by INS but reduces the momentum splitting to 0.055~r.l.u. Adding electrons increases the splitting while moving both branches outward. At fixed electron number, thermal broadening brings the axial peaks closer to the RIXS data, although their energies still average about 21~meV above experiment at 300~K.

Several sets of static exchange constants reproduce the neutron crossing positions but give only one maximum after Gaussian averaging. An energy scan near $(0.30,0,0.30)$ could distinguish the fits by resolving the two circular modes.

At $(0.27,0,0.25)$ the lower mode agrees with the 150~meV RIXS feature. The calculated dichroism changes sign near 170~meV, whereas the measured dichroism has the same sign in both energy intervals. At $\eta=4$~meV, suppressing the upper mode cannot reproduce the measured ratio. Varying the Cr scattering amplitudes also fails if they are energy independent and common to both channels. A microscopic calculation of the RIXS cross section could distinguish polarization effects from errors in the magnetic line shapes.

The present calculation omits SOC and hence gives a gapless mode at the zone center, where a uniform rotation costs no energy. The 13(2)~meV gap measured by INS~\cite{Singh} requires a relativistic treatment.

\begin{acknowledgments}
The work was supported by the U.S. Department of Energy Established Program to Stimulate Competitive Research (EPSCoR) under Grant No.~\mbox{DE-SC0024284}. Ames National Laboratory is operated for the U.S. Department of Energy by Iowa State University under Contract No.~\mbox{DE-AC02-07CH11358}.
\end{acknowledgments}
\appendix
\section{Calculation of the transverse susceptibility and its inverse}\label{app_response}

\subsection{Spin-flip transitions}
The same spin-flip transitions determine both $\chi$ and $X$. At each $\kvec$ we calculate the spin-up and spin-down eigenstates of the projected Hamiltonian separately. In one circular channel let $|u\rangle=|n\kvec\uparrow\rangle$ and $|v\rangle=|m,\kvec+\q,\downarrow\rangle$, with energies $u$ and $v$. In the cell Fourier convention the orbital parts of the spin-flip matrix elements for the site and exchange-field vertices are
\begin{align}
 V_{P_i}^{uv}&=\langle u|P_i|v\rangle,\nonumber\\
 V_{\beta_i}^{uv}&=\tfrac12\langle u|B(\kvec)P_i
                  +P_i B(\kvec+\q)|v\rangle .
 \label{app_vertices}
\end{align}
The two terms in $V_{\beta_i}^{uv}$ arise because the rotation acts on either end of a nonlocal exchange-field matrix element. Replacing $B$ by an onsite splitting would discard its intersite contributions.

For each transition, $V^{uv}$ contains the four site matrix elements followed by the four exchange-field matrix elements. The independent-electron susceptibility in Eq.~(\ref{bubble}) is
\begin{equation}
 {\cal P}(\q,z)=\frac{2}{N_k}\sum_{\kvec nm}
 \frac{f(u)-f(v)}{v-u-z}\,V^{uv}(V^{uv})^\dagger,
 \label{lehmann}
\end{equation}
where $N_k$ is the number of electronic wave vectors and $f$ is the occupation. Interchanging the two spin labels gives the opposite circular channel. The factor of two normalizes each channel to the static Cartesian response. At $z=0$, $D_\beta=C^\dagger$. At finite frequency each transition still has a Hermitian matrix of spectral weights, but the complex denominator in Eq.~(\ref{lehmann}) requires separate calculations of $C$ and $D_\beta$.

At zero temperature we integrate counterclockwise around the occupied levels on an ellipse $\mathcal C$ with right endpoint $\mu$. The occupations of the two levels give the static weight of each transition,
\begin{align}
 F(u)&=\frac{1}{2\pi i}\oint_{\mathcal C}
                      \frac{d\zeta}{\zeta-u},\nonumber\\
 -\frac{1}{2\pi i}\oint_{\mathcal C}
 \frac{d\zeta}{(\zeta-u)(\zeta-v)}
 &=\frac{F(u)-F(v)}{v-u}.
 \label{app_contour}
\end{align}
Here $F(u)$ is the occupation of level $u$. Only transitions across $\mu$ contribute at zero temperature on this mesh. At finite electronic temperature the static weight tends to $-f'(u)$ when $v\to u$. For the retarded response we group the static weights by the signed transition energy $\Delta=v-u$ and use the identity
\begin{equation}
 \frac{f(u)-f(v)}{\Delta-z}
 =\frac{f(u)-f(v)}{\Delta}
   \left(1+\frac{z}{\Delta-z}\right).
 \label{app_retarded}
\end{equation}
Degenerate states ($\Delta=0$) can contribute to the static response, but their contribution vanishes at finite $z$. This difference affects the axial dispersion (Appendix~\ref{axcheck}). We sum over $\kvec$ before calculating the induced field.

\subsection{Response to an external field}
Let $\varphi_i$ be the dimensionless transverse amplitude of the induced exchange field with shape $\beta_i$. The part of the perturbation that flips a spin is $-\sum_i(b_iP_i+\varphi_i\beta_i)$, where $b_i$ denotes the external field on site $i$. The resulting transverse spin density matrix $\delta\rho_\perp$ has projections $\delta m_i=\tr(P_i\delta\rho_\perp)$ and $\delta p_i=\tr(\beta_i\delta\rho_\perp)$. At a given $\q$ and $z$ they obey
\begin{align}
 \delta\bm m&=\chi_0\bm b+C\bm\varphi,\nonumber\\
 \delta\bm p&=D_\beta\bm b+K\bm\varphi .
 \label{app_coupled}
\end{align}
For a uniform rotation the induced exchange field and the transverse spin density rotate together. Their amplitudes satisfy $\delta\bm p=\Lambda\bm\varphi$, with $\Lambda=\diag(c_i)$ and $c_i=\tr(\beta_i m)$~\cite{InvMS,Dy}. We assume that the same relation holds for nonuniform, time-dependent rotations.

For an applied field $\bm b$, the second line of Eq.~(\ref{app_coupled}) determines $\bm\varphi$. With $L=\Lambda-K$ we obtain
\begin{align}
 L\bm\varphi&=D_\beta\bm b,\nonumber\\
 \chi(\q,z)&=\chi_0+C L^{-1}D_\beta .
 \label{app_direct}
\end{align}
The first term describes the response at fixed exchange field and the second accounts for the fields induced on Cr and Sb. The $3d$ probe used for RIXS changes the external vertices in $\chi_0$, $C$, and $D_\beta$, leaving $L$ unchanged.

\subsection{Fields required to tilt the moments}
For transverse moments $\delta\bm m$, the external field follows from the first line of Eq.~(\ref{app_coupled}), $\bm b=A(\delta\bm m-C\bm\varphi)$ with $A=\chi_0^{-1}$. The induced and external fields then satisfy
\begin{align}
 (L+D_\beta A C)\bm\varphi&=D_\beta A\,\delta\bm m,\nonumber\\
 X(\q,z)&=A-AC(L+D_\beta A C)^{-1}D_\beta A .
 \label{app_inverse}
\end{align}
Column $j$ of $X$ gives the fields needed to induce a unit transverse moment on site $j$ while keeping the transverse moments on the other three sites zero. Equation~(\ref{app_inverse}) gives Eq.~(\ref{inverse}) directly, even when the susceptibility in Eq.~(\ref{app_direct}) diverges for a uniform rotation.

At $(\q,z)=(\bm0,0)$, summing the exchange-field vertices gives $B$. The identity $2\langle u|B|v\rangle=(v-u)\langle u|v\rangle$ then yields
\begin{equation}
 C\bm1=\bm M,\qquad K\bm1=\bm c,\qquad
 X\bm M=0 ,
 \label{app_ward}
\end{equation}
where $\bm1$ is the column of ones, $\bm M=(M_i)$, and $\bm c=(c_i)$. To first order in a uniform rotation angle $\theta$, we have $\bm\varphi=\theta\bm1$, $\delta\bm m=\theta\bm M$, and $\bm b=0$. For this rotation $L$ has a zero eigenvalue, but we can still invert $L+D_\beta A C$ in Eq.~(\ref{app_inverse}).

\subsection{Exchange between Cr moments}
For $\bm b_L=0$, $\delta\bm m_C=\chi_{CC}\bm b_C$. Eliminating the induced Sb moments from $\bm b=X\delta\bm m$ gives $X_{\eff}=(\chi_{CC})^{-1}$ wherever the inverse exists [Eq.~(\ref{schur})]. Holding $\delta\bm m_L=0$ instead requires a compensating field on Sb and gives $X_{CC}$. The signed Cr moments in Eq.~(\ref{H}) relate each transverse moment to the angle of rotation. For a Cr site $i$ in the cell at the origin and a Cr site $j$ in cell $\R$, the pair exchange is
\begin{equation}
 J_{ij}(\R)=-\frac{s_i s_j}{N_q}\sum_{\q}
 e^{-i\q\cdot\R}\,{\cal H}_{ij}(\q).
 \label{app_real}
\end{equation}
Here $N_q$ is the number of wave vectors $\q$. For fractional reciprocal coordinates $\q\cdot\R=2\pi(hR_1+kR_2+lR_3)$. The term $i=j$ at $\R=0$ is excluded.

For all 3887 nonzero $\q$ at zero temperature we obtain $X\chi=I$ and $X_{\eff}\chi_{CC}=I$ within $2\times10^{-13}$ per element from Eqs.~(\ref{app_direct}) and (\ref{app_inverse}). At $\q=0$ each component of $X\bm M$ is smaller than $5\times10^{-13}$~eV in magnitude.

\section{Rotations of the exchange field and rigid spins}\label{other}
For comparison with Eq.~(\ref{inverse}) we calculated the energy of small rotations in three approximations using the same spin-polarized bands. In the spin-polarized RKKY calculation~\cite{Wang,Liech} we rotate only the onsite part of the exchange field, $P_i B(\R=0)P_i$. The independent-electron response $K_{\rm loc}$ to these local fields gives
\begin{equation}
 {\cal H}^{\rm loc}=\diag[K_{\rm loc}(0)\bm 1]-K_{\rm loc}(\q),
 \label{ordered_local}
\end{equation}
where $\bm 1$ denotes the vector of ones. When we rotate the full nonlocal exchange field, the contact term also couples different sites~\cite{Rot}. Including cell indices in $i,j$ gives
\begin{align}
 W^B_{ij}&=\tfrac14\tr\!\left[m\{P_i,\{P_j,B\}\}\right],\nonumber\\
 {\cal H}^{B}&=W^B-K .
 \label{ordered_field}
\end{align}
At zero frequency, rotating the exchange field by $\bm\theta$ induces transverse moments $C\bm\theta$. A rigid rotation of the moments requires $M\bm\theta$, with $M=\diag(M_i)$. The constraining field supplies the difference, $\chi_0\bm b=(M-C)\bm\theta$. Eliminating $\bm b$ gives~\cite{Dy}
\begin{equation}
 {\cal H}^{\rm RSA}={\cal H}^{B}
 +(M-C)^\dagger\chi_0^{-1}(M-C).
 \label{ordered_rsa}
\end{equation}
In Paper~II, Eq.~(B2), we derive this correction from the second derivatives of the constrained energy with respect to the rotation angles and fields. In all three calculations we impose zero torque on each Sb exchange field at every $\q$. In the RSA this leaves the transverse Sb moments fixed at zero. The condition in Eq.~(\ref{schur}) instead sets the external field on Sb to zero, allowing a transverse moment to develop.

All methods for calculating $J_{ij}$ described in the papers on rotational perturbation theory~\cite{Rot} and magnetic susceptibility~\cite{InvMS} have been incorporated into the computational package JAMES~\cite{JAMES}.

\section{Numerical convergence}\label{numerics}
On the main mesh (level spacing 0.177~meV at $\mu$), contour and direct sums agree to $10^{-10}$ in eV-based units. Using 720 instead of 432 points on the upper half-ellipse changes residues by less than $10^{-14}$.

Distant couplings converge slowly. For comparisons across meshes and fillings we retain 284 symmetry classes at 220 distances below 32.754~\AA. Refining the electronic mesh changes $J_1$ more than heating to 300~K (Tables~\ref{tebond} and \ref{meshJ}). Doubling the $k_z$ sampling changes the Sb contribution to $J_1$ by only 0.02~meV (19.16 to 19.18~meV).

\begin{table}[!tbp]
\caption{\label{meshJ}Zero-temperature exchange (meV) and $F_{11}$ [Eq.~(\ref{fraction})] at fixed $\q$ mesh. Response and contact terms are averaged before inversion. Interleaving $k_z$ planes (last row) gives $J_2=16.90$, $J_3=-9.61$~meV.}
\begin{ruledtabular}
\begin{tabular}{lrrr}
$\kvec$ mesh & $J_1$ & $\Delta J$ & $F_{11}$\\
\hline
$18\times18\times24$ & $-72.51$ & $-4.96$ & 0.900\\
$36\times36\times24$ & $-69.55$ & $-4.87$ & 0.953\\
$36\times36\times48$ & $-71.36$ & $-4.70$ & 0.970\\
\end{tabular}
\end{ruledtabular}
\end{table}

For INS we interpolate the resonance positions linearly between points spaced by 2~meV or 0.025~r.l.u. We include both signs of the transition energy on shifted $40\times40\times20$ meshes containing $\kvec$ and $\kvec+\q$. At fixed $\mu$ the $40^3$ and $80\times80\times40$ meshes give 37.997 and 37.996 electrons per cell with $|[X(\bm0,0)M\bm1]_i|<10^{-10}$~eV.

Along $\Gamma$--L the respective splittings are 43.9 and 42.4~meV for the resonances ($h=0.30$, $\eta=4$~meV) and 4.1 and 8.6~meV in LSWT ($h=0.20$). At A the $40^3$ mesh gives peaks at 184, 168, and 120~meV for $\delta\mu=-25,0,+25$~meV. The mesh dependence is strongest for electron addition (Table~\ref{fill}).

At 180~meV ($\eta=8$~meV) the circular peaks are 0.075, 0.100, and 0.125~r.l.u.\ apart for $L=2.80$, 2.85, and 2.90. Comparison with INS requires averaging over the measured $L$ range.

\section{Axial dispersion and RIXS}\label{axcheck}
For $\q=(0,0,L)$, reversing $k_z$ connects $\kvec$ and $\kvec+\q$ when $2k_z=-L$ up to a reciprocal lattice vector. The opposite-spin partners at these wave vectors have the same energy. Their static weight $-f'(u)$ at finite $T_e$ is concentrated within $k_{\rm B}T_e$ of $\mu$. At finite frequency it vanishes [Eq.~(\ref{lehmann})].

At A the exchange between sublattices makes no off-diagonal contribution to the spin-wave matrix. Equation~(\ref{SW}) then gives
\begin{equation}
 S E_{\rm A}^{\sw}=-\sum_{\R}J_{AB}(\R)
       +2\!\!\sum_{\R\,:\,R_3\ {\rm odd}}\!\!J_{AA}(\R).
 \label{axial_energy}
\end{equation}
On the $36\times36\times24$ mesh, raising the electronic temperature from 0 to 5~K changes the intersublattice contribution ($-V$ in Paper~II) from $254.0$ to $252.2$~meV. The contribution from the same sublattice, including both 8.99~\AA\ paths, falls from $-44.3$ to $-79.3$~meV despite little change in the leading bonds.

The LSWT energy thus drops from 137.6 to 113.4~meV. At 5~K, omitting degenerate pairs restores the energy to 137.4~meV. Retaining all pairs but shifting the $k_z$ mesh by half a step gives 132.2~meV.

For 48 and 96 unshifted $k_z$ planes, the energies (meV) are 137.9 and 127.8 at 0~K, 122.7 and 122.9 at 5~K, and 120.8 for both at 300~K. With $\mu(T_e)$ fixed at its 24-plane value, the filling varies by less than 0.01 electron per cell. The low-temperature shift is too sensitive to sampling to establish magnon softening.

On the $200\times60\times40$ RIXS mesh, $\mu$ drops 17.6~meV from 5 to 300~K at fixed filling. Projecting only the external vertices in Eq.~(\ref{app_direct}) onto Cr $3d$ gives
\begin{equation}
 \chi_{dd}=\chi_{dd}^{0}+C_d[\diag(c_i)-K]^{-1}D_d ,
 \label{rixs_probe}
\end{equation}
with full exchange-field vertices in $C_d$ and $D_d$. With the full Cr projectors at the zero-temperature $\mu$, the inverse Cr susceptibility agrees with Eq.~(\ref{schur}) to $2\times10^{-12}$~eV at A, $(0.27,0,0.25)$ and $(0.30,0,0.30)$ for $\eta=4$, 8 and 15~meV.

At 300~K halving the sampling along the first reciprocal axis can shift peaks before convolution but leaves the convolved axial rms error at 21.4~meV and changes $\mathcal R$ by less than 0.001.

Aligning the elastic peaks for opposite helicities~\cite{BinData} on a common interpolated energy grid changes $\mathcal R$ from 0.512 to 0.509. Shifting both windows by $-10$ or $+10$~meV gives 0.64 or 0.42. For either shift at 300~K, equal site amplitudes give a negative ratio and both eigenvalues of the matrix in Eq.~(\ref{criterion}) remain negative at $\eta=4$~meV.

Subtracting a linear background fitted over 280--420~meV gives 0.40 for the original windows. The calculated spectra exclude this ratio at $\eta=4$ and 8~meV but allow it at 15~meV.


\begin{thebibliography}{27}
\bibitem{Yang} G. Yang \textit{et al.}, \refdoi{10.1038/s41467-025-56647-7}{Nat. Commun. \textbf{16}, 1442 (2025)}.
\bibitem{Singh} A. K. Singh \textit{et al.}, \refdoi{10.1103/v5q5-7mnh}{Phys. Rev. B \textbf{114}, L320406 (2026)}. For the numerical comparison see Fig.~3 and the associated text in \href{https://arxiv.org/abs/2511.16086v3}{arXiv:2511.16086v3}.
\bibitem{Zhang} Y.-F. Zhang, X.-S. Ni, K. Chen, and K. Cao, \refdoi{10.1103/PhysRevB.111.174451}{Phys. Rev. B \textbf{111}, 174451 (2025)}.
\bibitem{Misawa} R. Misawa \textit{et al.}, \refdoi{10.1038/s41586-026-11344-3}{Nature \textbf{660}, 387 (2026)}.
\bibitem{Beida} W. Beida, E. \c{S}a\c{s}{\i}o\u{g}lu, C. Friedrich, G. Bihlmayer, Y. Mokrousov, and S. Bl\"ugel, \refdoi{10.1038/s41535-025-00818-8}{npj Quantum Mater. \textbf{10}, 97 (2025)}.
\bibitem{Tas} M. Tas, The magnon spectra of $g$-type altermagnet bulk CrSb, \href{https://arxiv.org/abs/2510.03759}{arXiv:2510.03759 (2025)}.
\bibitem{Cable} P. Radhakrishna and J. W. Cable, \refdoi{10.1103/PhysRevB.54.11940}{Phys. Rev. B \textbf{54}, 11940 (1996)}.
\bibitem{Rezende} R. L. Rodr\'iguez-Su\'arez, B. Freelon, and S. M. Rezende, \refdoi{10.1103/tlr8-x8cx}{Phys. Rev. B \textbf{114}, 134411 (2026)}.
\bibitem{Biniskos} N. Biniskos \textit{et al.}, \refdoi{10.1038/s41467-025-64322-0}{Nat. Commun. \textbf{16}, 9311 (2025)}.
\bibitem{Elmers} H.-J. Elmers \textit{et al.}, Direct observation of chiral magnon splitting in altermagnetic CrSb, \refdoi{10.21203/rs.3.rs-9857896/v1}{Research Square, rs-9857896/v1 (2026)}.
\bibitem{Antropov} V. P. Antropov, \refdoi{10.1016/S0304-8853(03)00206-3}{J. Magn. Magn. Mater. \textbf{262}, L192 (2003)}.
\bibitem{Solovyev} I. V. Solovyev, \refdoi{10.1103/PhysRevB.103.104428}{Phys. Rev. B \textbf{103}, 104428 (2021)}.
\bibitem{InvMS} V. Antropov, Magnetic susceptibility approach to magnetic interactions (unpublished).
\bibitem{Woodgate} C. D. Woodgate, N. Menai, A. Ernst, and J. B. Staunton, \href{https://arxiv.org/abs/2603.15035v2}{arXiv:2603.15035v2 (2026)}, Supplemental Material, Eqs.~(S12) and (S13).
\bibitem{BinData} N. Biniskos \textit{et al.}, Figshare (2025), \refdoi{10.6084/m9.figshare.30081514.v1}{10.6084/m9.\allowbreak figshare.30081514.v1}.
\bibitem{Thermal} Z. Zhang and V. Antropov, Exchange interactions in altermagnetic CrSb. II. Magnetic short-range order (companion paper, unpublished).
\bibitem{Rot} V. Antropov, Rotational perturbation theory for magnetic interactions, \href{https://arxiv.org/abs/2610.36424}{arXiv:2610.36424 (2026)}.
\bibitem{Dy} F. Zhang, S. Chen, Y. Sun, C.-Z. Wang, and V. Antropov, Exchange response and dipolar selection of magnetic order in DyAgGe (unpublished).
\bibitem{QE} P. Giannozzi \textit{et al.}, \refdoi{10.1088/0953-8984/21/39/395502}{J. Phys. Condens. Matter \textbf{21}, 395502 (2009)}.
\bibitem{PBE} J. P. Perdew, K. Burke, and M. Ernzerhof, \refdoi{10.1103/PhysRevLett.77.3865}{Phys. Rev. Lett. \textbf{77}, 3865 (1996)}.
\bibitem{DalCorso} A. Dal Corso, \refdoi{10.1016/j.commatsci.2014.07.043}{Comput. Mater. Sci. \textbf{95}, 337 (2014)}.
\bibitem{Devaraj} N. Devaraj, A. Bose, M. A. Reja, A. Bandyopadhyay, and A. Narayan, Altermagnetism from the viewpoint of chemistry, \href{https://arxiv.org/abs/2609.06159}{arXiv:2609.06159 (2026)}.
\bibitem{SeqData} J. Gaudet \textit{et al.}, SEQUOIA, ORNL (2026), \refdoi{10.14461/oncat.data/17428573}{10.14461/\allowbreak oncat.data/17428573}.
\bibitem{Haverkort} M. W. Haverkort, \refdoi{10.1103/PhysRevLett.105.167404}{Phys. Rev. Lett. \textbf{105}, 167404 (2010)}.
\bibitem{Wang} C. S. Wang, R. E. Prange, and V. Korenman, \refdoi{10.1103/PhysRevB.25.5766}{Phys. Rev. B \textbf{25}, 5766 (1982)}.
\bibitem{Liech} A. I. Liechtenstein, M. I. Katsnelson, and V. A. Gubanov, \refdoi{10.1088/0305-4608/14/7/007}{J. Phys. F \textbf{14}, L125 (1984)}.
\bibitem{JAMES} The JAMES computational package is available on suitable request. It currently supports only Quantum ESPRESSO (QE) and ELK.

\end{thebibliography}
\end{document}